\documentclass[acmsmall,screen,nonacm]{acmart}
\usepackage[ruled,vlined,linesnumbered,noend]{algorithm2e}
\usepackage{pgfplots}
\pgfplotsset{compat=1.17}
\usepackage{booktabs}

\newcommand{\MaxEGS}{\textsc{MaxEGS}}
\newcommand{\Naive}{\textsc{Naive}}
\newcommand{\Threshold}{\textsc{Threshold}}
\newcommand{\Unsat}{\textsc{Unsat}}
\newcommand{\hard}{\mathsf{hard}}
\newcommand{\score}{\mathsf{sc}}
\newcommand{\inc}{\mathrm{inc}}
\newcommand{\derives}{\mathrel{{:}\text{-}}}

\definecolor{cMaxEGS}{RGB}{31,90,138}
\definecolor{cThreshold}{RGB}{196,106,0}
\definecolor{cNaive}{RGB}{46,139,87}
\definecolor{cSlow}{RGB}{168,58,58}

\begin{document}

\title{Maximum Synthesis of Conjunctive Queries by Example-Guided Branch and Bound}

\author{Satpreet Makhija}
\email{satpreet.makhija@alumni.ashoka.edu.in}
\affiliation{\institution{Ashoka University}\global\csname @ACM@countrypresenttrue\endcsname}

\begin{abstract}
Example-guided synthesis (EGS) finds a relational query that derives every positive example and no
negative one. A single wrong label can make that impossible, and the search then ends without a query.
We extend EGS, for single conjunctive queries, to the \emph{maximum synthesis} problem: given hard
constraints and a set of soft examples, return a query that meets every hard constraint and satisfies
as many soft examples as possible. The extension, \MaxEGS, replaces the priority function and the
first-solution stopping rule of EGS with a branch and bound. Adding an atom to a conjunctive query can
only shrink its output, so the number of soft examples that a partial query derives bounds the score of
every query below it. \MaxEGS\ returns a query of maximum score in its bounded search space, and it needs no
error threshold from the user. On 156 instances, 150 of them built from EGS benchmark targets, an OCaml prototype
solves 147 within 8 seconds. A threshold-relaxation baseline solves 85, and subset enumeration solves 82
of the 146 it attempts. On 75 targets with clean labels, the solver time of \MaxEGS\ is a median
$10.3\times$ lower than that of EGS.
\end{abstract}


\maketitle

\section{Introduction}

Example-guided synthesis (EGS)~\cite{egs} learns relational queries from input-output examples. The user
supplies a database, the output tuples they want, and the output tuples they do not want. EGS returns a
query that derives all of the first kind and none of the second. It searches efficiently because it reads
candidate queries off the data: constants that occur together in the input suggest which joins to try.

The specification is all or nothing. If one positive label is wrong, two things can happen. There may be no
query that fits, and the user learns only that the task is unrealizable. Or, because EGS may return a union of
rules, it may cover the wrong label with an extra rule, and the user gets no sign that anything is amiss. Either way,
the user is not given the single rule that fits as many labels as possible.

This paper extends EGS to that case. We split the examples into a \emph{hard} part, which the query must
satisfy, and a \emph{soft} part, which it should satisfy as far as possible. The task is to return a query
that meets the hard part and satisfies the largest number of soft examples. This is the \emph{maximum
synthesis} problem, applied to conjunctive queries. We take the general formulation of maximum
synthesis as given (see the Acknowledgments). Our contribution is the algorithm that solves it for conjunctive
queries.

The algorithm, \MaxEGS, rests on one property of conjunctive queries. Adding an atom to the body of a query
can only remove output tuples. If a partial query already fails to derive a soft positive example, no
extension of it will derive that example. The number of soft examples a partial query still derives is
therefore an upper bound on the score of everything below it. EGS searches the same kind of space
but stops at the first query that explains the positive example at hand. \MaxEGS\ keeps the best query found so
far, discards any branch whose bound cannot beat it, and stops when no branch is left.

We make three contributions.
\begin{itemize}
\item \textbf{An algorithm.} \MaxEGS\ extends EGS from exact to maximum synthesis for single conjunctive
queries (Section~\ref{sec:maxegs}). Unlike an earlier noise-tolerant
variant of EGS~\cite{thakkarthesis}, it does not ask the user for an error threshold.
\item \textbf{A correctness proof.} \MaxEGS\ terminates with a query of maximum score in its bounded search
space, or reports that no query in the space meets the hard constraints (Theorem~\ref{thm:correct} and
Corollary~\ref{cor:cq}).
\item \textbf{An evaluation.} On 156 instances we compare \MaxEGS\ with two exact baselines, and on 75
targets with clean labels we compare it with EGS (Section~\ref{sec:eval}).
\end{itemize}

\section{Problem}

\subsection{Maximum synthesis}

\begin{definition}[Maximum synthesis]\label{def:max}
Let $\mathcal{P}$ be a set of programs. Given a hard constraint $\varphi_H$ and a finite set of soft
constraints $\Lambda=\{s_1,\dots,s_n\}$ over $\mathcal{P}$, find a program $P\in\mathcal{P}$ and a subset
$T\subseteq\Lambda$ of maximum size such that $P\models\varphi_H$ and $P\models s$ for every $s\in T$. If no
program satisfies $\varphi_H$, the answer is \Unsat.
\end{definition}

When programs are truth assignments and constraints are clauses, this is partial MaxSAT~\cite{fumalik}.

\subsection{Conjunctive queries}\label{sec:cq}

A database $D$ is a finite set of facts. Its active domain $\mathit{adom}(D)$ is the set of constants that
occur in it. A \emph{conjunctive query} (CQ) of arity $a$ has the form
\[
q(x_1,\dots,x_a) \derives A_1,\dots,A_\ell,
\]
where each $A_i$ is a relation applied to variables. Its output is
\[
q(D)=\{(v(x_1),\dots,v(x_a)) \;:\; v \text{ maps the variables of } q \text{ to } \mathit{adom}(D)
\text{ and } v(A_i)\in D \text{ for every } i\}.
\]
A CQ is \emph{safe} if every head variable occurs in its body. Unsafe queries arise only as intermediate
nodes of the search. Under the definition above, a head variable that is not yet bound ranges over the
active domain.

An instance of maximum synthesis for CQs is a tuple $(D,H^+,E^-,E^+)$ of a database, a set $H^+$ of hard
positive tuples, a set $E^-$ of hard negative tuples, and a set $E^+$ of $n$ soft positive tuples. We write
\[
\hard(q)\iff H^+\subseteq q(D)\ \text{ and }\ q(D)\cap E^-=\emptyset,
\qquad
\score(q)=|E^+\cap q(D)|.
\]
The task is to find a safe CQ $q$ with $\hard(q)$ that maximizes $\score(q)$. The set $T$ of
Definition~\ref{def:max} is then $E^+\cap q(D)$, and the remaining soft tuples are the ones the query gives up. The sets
$E^+$ and $E^-$ may overlap, in which case the shared tuples are always given up. If the soft examples carry positive
weights, $\score$ becomes the total weight of the derived tuples, and nothing below changes except that
scores are no longer counts.

\subsection{Running example}\label{sec:example}

A clinician wants a rule that characterizes patients with a suspected flu. The labels come partly from
laboratory tests and partly from manual chart review. Table~\ref{tab:flu} shows six patients. The labels of
$p_3$ (positive), $p_4$ and $p_6$ (negative) are confirmed by a test and are hard. The positive labels of
$p_1$, $p_2$ and $p_5$ come from chart review and are soft.

\begin{table}[t]
\caption{Six patients with their recorded symptoms. The labels of $p_3$, $p_4$ and $p_6$ are hard; those of
$p_1$, $p_2$ and $p_5$ are soft.}\label{tab:flu}
\begin{tabular}{lcccccl}
\toprule
Patient & fever & sore\_throat & cough & body\_ache && Label\\
\midrule
$p_1$ & \checkmark & & & \checkmark && positive (soft)\\
$p_2$ & \checkmark & & \checkmark & && positive (soft)\\
$p_3$ & \checkmark & & & && positive (hard)\\
$p_4$ & & \checkmark & \checkmark & && negative (hard)\\
$p_5$ & \checkmark & \checkmark & \checkmark & && positive (soft)\\
$p_6$ & \checkmark & \checkmark & & && negative (hard)\\
\bottomrule
\end{tabular}
\end{table}

The database has one unary relation per symptom and one per absent symptom, such as
$\mathit{no\_sore\_throat}$. A rule that derives $p_3$ can use only atoms that hold of $p_3$: fever,
no\_sore\_throat, no\_cough and no\_body\_ache. Of these, only no\_sore\_throat is false of $p_6$, so every rule that
satisfies the hard labels contains it. It is also false of $p_5$. No single rule therefore satisfies all six
labels. The best that a rule can do is to derive $p_1$ and $p_2$ and give up $p_5$, for a score of 2.

\section{Background: Example-Guided Synthesis}\label{sec:egs}

EGS~\cite{egs} explains one positive tuple $t$ at a time. Its central object is the \emph{constant
co-occurrence graph}, whose vertices are the constants of $D$ and whose edges join constants that appear in
the same fact. An \emph{enumeration context} is a non-empty set of facts $C\subseteq D$. A context and a target
tuple determine a query $r_{C\mapsto t}$, obtained by replacing each constant in $C$ and in $t$ with its own
variable. The context \emph{explains} $t$ if $r_{C\mapsto t}$ derives $t$ and no negative tuple.

The search starts from the single facts that contain a constant of $t$; a tuple with several fields is explained one
field at a time. It keeps contexts in a priority
queue and extends them with adjacent facts of the co-occurrence graph. The priority is either the size of
the context or the number of negative tuples eliminated per atom. The first context that explains $t$ is
returned. If the queue empties, no conjunctive query derives $t$ and avoids the negatives, and the answer is
\textsf{unsat}. For several positive tuples, EGS repeatedly explains one that is not yet derived and returns
the union of the rules. It returns \textsf{unsat} if some tuple cannot be explained.

Two features matter here. First, the search has no notion of a partly successful query: a query either
explains its tuple or is extended further. Second, the union gives every positive tuple its own chance of a
rule, including a mislabeled one. In the running example, the rule with body fever, sore\_throat, cough derives
$p_5$ and neither hard negative, so a union can satisfy all six labels by giving the suspect patient a rule of
its own. Asking for the single rule that fits the most examples rules this out.

\section{\MaxEGS: Branch and Bound over Conjunctive Queries}\label{sec:maxegs}

\subsection{Specialization only loses tuples}

We say that $q'$ \emph{specializes} $q$ if $q'$ has the same head as $q$ and its body contains every atom of
$q$, up to renaming of variables.

\begin{lemma}\label{lem:mono}
If $q'$ specializes $q$, then $q'(D)\subseteq q(D)$ for every database $D$. Consequently:
\begin{enumerate}
\item if $q(D)\cap E^-=\emptyset$, then $q'(D)\cap E^-=\emptyset$;
\item if $q$ does not derive some tuple of $H^+$, neither does $q'$;
\item $\score(q')\le\score(q)$.
\end{enumerate}
\end{lemma}
\begin{proof}
A map $v$ that sends every atom of $q'$ to a fact of $D$ also sends every atom of $q$ to a fact of $D$, and
the two queries share their head. The three consequences follow from the containment.
\end{proof}

Negatives that have been excluded stay excluded, and positives that have been lost stay lost. EGS relies on
the first fact. The second and third give us a bound.

\subsection{The search space}

We state the algorithm for an abstract search space, because its proof uses nothing about CQs beyond a bound
of this kind.

\begin{definition}[Bounded search space]\label{def:space}
A \emph{bounded search space} consists of a finite directed graph $\mathcal{N}$ in which every node is
reachable from a root $P_\top$; a set $\mathcal{W}\subseteq\mathcal{N}$ of \emph{witness} nodes; a predicate
$\hard$ and a score $\score:\mathcal{W}\to\{0,\dots,n\}$ on witnesses; and a bound
$U:\mathcal{N}\to\{-1,0,\dots,n\}$ such that $\score(W)\le U(P)$ for every node $P$ and every witness $W$ that
satisfies $\hard(W)$ and is reachable from $P$. The \emph{optimum} is the largest $\score(W)$ over witnesses with $\hard(W)$, or \Unsat\ if there are none.
\end{definition}

For conjunctive queries, fix a bound $b$ on the number of body atoms. The space $\mathcal{S}_b$ is defined as
follows.
\begin{itemize}
\item The nodes are the CQs with the given head and at most $b$ atoms, up to renaming of variables. The root
has an empty body.
\item The successors of $q$ are the queries obtained by adding one atom, whose variables may be old or new.
\item The witnesses are the safe queries. The predicate $\hard$ and the score $\score$ are as defined in
Section~\ref{sec:cq}.
\item The bound is $U(q)=\score(q)$ if $H^+\subseteq q(D)$, and $U(q)=-1$ otherwise.
\end{itemize}

\begin{proposition}\label{prop:space}
$\mathcal{S}_b$ is a bounded search space, and its witnesses are exactly the safe CQs with at most $b$
atoms.
\end{proposition}
\begin{proof}
There are finitely many relations, so there are finitely many CQs with at most $b$ atoms up to renaming.
Every such query is reached from the root by adding its atoms one at a time. If $W$ is reachable from $q$, then $W$
specializes $q$. By Lemma~\ref{lem:mono}, $\score(W)\le\score(q)$, and if $q$ misses a tuple of
$H^+$, then so does $W$, so $\hard(W)$ is false. In both cases the condition on $U$ holds.
\end{proof}

\subsection{The algorithm}

\begin{algorithm}[t]
\caption{\MaxEGS}\label{alg:maxegs}
\KwIn{a bounded search space $(\mathcal{N},P_\top,\mathcal{W},\hard,\score,U)$}
\KwOut{a witness that satisfies $\hard$ and has maximum score, or \Unsat}
$P_\inc\gets\bot$;\quad $k_\inc\gets-1$\;
push $P_\top$ onto the frontier;\quad $\mathit{seen}\gets\{P_\top\}$\;
\While{the frontier is not empty}{
  pop a node $P$ with the largest $U(P)$\;
  \lIf(\tcp*[f]{no witness below $P$ beats the incumbent}){$U(P)\le k_\inc$}{\textbf{continue}}
  \If{$P\in\mathcal{W}$ and $\hard(P)$ and $\score(P)>k_\inc$}{
    $P_\inc\gets P$;\quad $k_\inc\gets\score(P)$\;
    \lIf{$U(P)\le k_\inc$}{\textbf{continue}}
  }
  \ForEach{successor $P'$ of $P$ with $P'\notin\mathit{seen}$}{
    add $P'$ to $\mathit{seen}$;\quad push $P'$ onto the frontier\;
  }
}
\lIf{$P_\inc=\bot$}{\Return \Unsat}
\Return $P_\inc$\;
\end{algorithm}

Algorithm~\ref{alg:maxegs} is a best-first branch and bound. It keeps the best witness found so far, the
\emph{incumbent}, and its score $k_\inc$. A node is discarded when its bound does not exceed $k_\inc$.

\begin{theorem}[Correctness]\label{thm:correct}
On every bounded search space, Algorithm~\ref{alg:maxegs} terminates. It returns a witness that satisfies
$\hard$ and has maximum score, or \Unsat\ if no witness satisfies $\hard$.
\end{theorem}
\begin{proof}
\emph{Termination.} The graph is finite and $\mathit{seen}$ ensures that each node is pushed at most once.

\emph{Soundness.} The incumbent changes only at a witness that satisfies $\hard$, and $k_\inc$ is then its score.

\emph{Optimality.} If no witness satisfies $\hard$, the incumbent never changes and the result is \Unsat.
Otherwise let $W^*$ be a witness that satisfies $\hard$ and has maximum score $k^*$, and let
$P_\top=P_0,P_1,\dots,P_m=W^*$ be a path in the graph. By the condition on $U$, every $P_i$ has
$U(P_i)\ge k^*$. Suppose that $k_\inc<k^*$ throughout the run. We show by induction that every $P_i$ is popped.
The root is pushed at the start. If $P_i$ is popped, neither \textbf{continue} is taken, because
$U(P_i)\ge k^*>k_\inc$. So every successor of $P_i$, including $P_{i+1}$, has been pushed by the end of that
iteration, now or earlier. Every pushed node is eventually popped, because the loop ends only when the frontier is
empty. Hence $W^*$ is popped, and $k_\inc$ becomes at least $\score(W^*)=k^*$, a contradiction. So $k_\inc$
reaches $k^*$. It cannot exceed $k^*$, by soundness and the choice of $k^*$.
\end{proof}

\begin{corollary}\label{cor:cq}
On $\mathcal{S}_b$, \MaxEGS\ returns a safe CQ with at most $b$ atoms that satisfies every hard example and
derives the largest number of soft examples among such CQs, or \Unsat\ if there is no such CQ.
\end{corollary}

In $\mathcal{S}_b$ the bound of a node that derives all of $H^+$ equals its score. Once a query is safe and
satisfies the hard examples, none of its specializations can score higher, so it is never expanded. The
search expands only queries that are still unsafe or still derive a hard negative.

\paragraph{Running example.} All relations are unary here, so an atom over a second variable does not change the
output, and we leave such atoms out. The root derives all patients and has bound 3. Of its eight successors,
sore\_throat, cough, body\_ache and no\_fever do not derive $p_3$. They get bound $-1$ and are discarded. The
query with body fever derives $\{p_1,p_2,p_3,p_5,p_6\}$. It has bound 3 but derives the hard negative $p_6$, so
it is expanded. None of its successors has a bound above 2. The next node with bound 2 may be no\_sore\_throat,
which derives $\{p_1,p_2,p_3\}$ and satisfies the hard labels. It becomes the incumbent with score 2. Every remaining
node has bound at most 2, so the search ends. Evaluating the returned rule shows the label it gives up, $p_5$.
The rule with body fever, no\_sore\_throat has the same score; which of the two is returned depends on how ties are
broken.

\subsection{What changes relative to EGS}

\begin{table}[t]
\caption{EGS and \MaxEGS\ side by side.}\label{tab:delta}
\begin{tabular}{p{0.2\linewidth}p{0.34\linewidth}p{0.34\linewidth}}
\toprule
& EGS~\cite{egs} & \MaxEGS\\
\midrule
Goal & Explain every positive tuple & Derive as many soft tuples as possible\\
Result & Union of CQs & One CQ\\
Candidates & Facts around the tuple in the co-occurrence graph & Any atom over old or new variables\\
Order of search & Context size, or negatives eliminated per atom & Number of soft tuples still derived\\
Stops when & A context explains the tuple & No open node can beat the incumbent\\
If a label is wrong & \textsf{unsat}, or an extra rule for it & Best single query, which gives up some soft tuples\\
Complete for & All CQs, for one tuple & All CQs with at most $b$ atoms\\
\bottomrule
\end{tabular}
\end{table}

Table~\ref{tab:delta} summarizes the differences. EGS and \MaxEGS\ both specialize queries step by step and both rely on
Lemma~\ref{lem:mono}. They differ in where candidates come from. EGS builds each candidate from facts around one positive
tuple, so every candidate derives that tuple. \MaxEGS\ does not commit to a tuple in advance, because any soft tuple may be the
one to give up. It therefore specializes a query atom by atom and lets all the soft examples together guide the search.
The soft score takes the place of the EGS priority function, and it plays a second
role that a priority cannot: it proves that a branch is not worth exploring.

Our prototype implements Algorithm~\ref{alg:maxegs} on this space as an \emph{occurrence-partitioned} branch
and bound. It enumerates the successors of a query in an order that exploits how the occurrences of constants
in the database are partitioned. Theorem~\ref{thm:correct} holds for any order, as long as every successor is
eventually generated. The theorem is about Algorithm~\ref{alg:maxegs}. We have not formally verified the prototype.

\section{Evaluation}\label{sec:eval}

\subsection{Setup}

\paragraph{Prototype.} The prototype is written in OCaml and runs on a single core. Each run has a wall-clock
budget of 8\,s unless stated otherwise. \MaxEGS\ also has a \emph{search cap}: it stops after 200{,}000 nodes or
10{,}000 roots, the queries from which the prototype starts its search. A run that hits the time budget or the cap counts as
unsolved, because its result is not certified to be optimal.

\paragraph{Baselines.} We compare with two exact methods. All three methods use the same exhaustive CQ enumerator as
their inner engine.
\begin{itemize}
\item \Naive\ enumerates subsets $T\subseteq E^+$ from largest to smallest and asks the engine for a CQ that
satisfies the hard examples and derives all of $T$. The first success is optimal. We skip instances with
$n>15$, where there are too many subsets.
\item \Threshold\ asks, for $K=0,1,2,\dots$, whether some CQ satisfies the hard examples and misses at most $K$
soft examples. The first success is optimal. Raising the number of soft
constraints that may fail until a solution appears is standard for partial MaxSAT.
\end{itemize}

\paragraph{Instances.} There are 156 instances in three sets.
\begin{itemize}
\item \textsc{Clean} (75): targets of the EGS benchmark suite for which EGS synthesizes a single CQ. The
positives are soft and the negatives are hard. The labels are consistent, so the optimum is $n$.
\item \textsc{Perturbed} (75): each \textsc{Clean} instance with one hard negative tuple copied into the soft
positives. No query that satisfies the hard examples derives that tuple, and the clean target derives all the others, so the optimum is $n-1$, where $n$ counts the added tuple.
\item \textsc{Diag} (6): diagnostic instances that exercise corner cases of occurrence partitioning. Some have
no single-CQ solution or lie outside the search bounds of the prototype.
\end{itemize}
On \textsc{Clean} and \textsc{Perturbed} the optimum is known by construction and no CQ of any size can score higher, so the
results on these 150 instances do not depend on how large a query the prototype considers. On \textsc{Diag}, the
optimum is relative to the prototype's search bounds.

\subsection{Comparison with the baselines}

\begin{table}[t]
\caption{Instances solved within 8\,s, and median solver time in seconds over the instances each method solves.
\Naive\ skips instances with $n>15$. The last column counts instances that all three methods solve; they agree on
the optimum every time.}\label{tab:main}
\begin{tabular}{lrrrrrrr}
\toprule
& \multicolumn{2}{c}{\Naive} & \multicolumn{2}{c}{\Threshold} & \multicolumn{2}{c}{\MaxEGS} & \\
\cmidrule(lr){2-3}\cmidrule(lr){4-5}\cmidrule(lr){6-7}
Set & solved & median & solved & median & solved & median & all agree\\
\midrule
\textsc{Diag} (6) & 1 of 2 & 0.0009 & 2 & 3.06 & 3 & 0.003 & 1\\
\textsc{Clean} (75) & 43 of 72 & 0.057 & 44 & 0.061 & 72 & 0.007 & 43\\
\textsc{Perturbed} (75) & 38 of 72 & 0.137 & 39 & 0.210 & 72 & 0.007 & 38\\
\midrule
Total (156) & 82 of 146 & & 85 & & 147 & & 82\\
\bottomrule
\end{tabular}
\end{table}

\begin{figure}[t]
\begin{tikzpicture}
\begin{axis}[width=0.72\linewidth,height=5.4cm,xmode=log,xmin=0.001,xmax=8,ymin=0,ymax=1,
 xtick={0.001,0.01,0.1,1,8},xticklabels={0.001,0.01,0.1,1,8},ytick={0,0.25,0.5,0.75,1},yticklabels={0,0.25,0.5,0.75,1},
 xlabel={Runtime (s, log scale)},ylabel={Fraction solved},grid=major,grid style={black!12},
 axis lines=left,tick align=outside,minor tick style={draw=none},clip=false,label style={font=\small},ticklabel style={font=\small}]
\addplot[cMaxEGS,very thick] table[x=t,y=frac] {cdf-maxegs.dat};
\addplot[cNaive,very thick,densely dotted] table[x=t,y=frac] {cdf-naive.dat};
\addplot[cThreshold,very thick,dashed] table[x=t,y=frac] {cdf-threshold.dat};
\node[anchor=west,font=\small,cMaxEGS] at (axis cs:8.4,0.94) {\MaxEGS};
\node[anchor=west,font=\small,cNaive] at (axis cs:8.4,0.61) {\Naive};
\node[anchor=west,font=\small,cThreshold] at (axis cs:8.4,0.51) {\Threshold};
\end{axis}
\end{tikzpicture}
\caption{Fraction of attempted instances solved within a given time, over all three sets. \Naive\ is measured over the
146 instances it attempts, the others over all 156.}\label{fig:cdf}
\Description{Cumulative curves. MaxEGS rises fastest and ends at 0.94. Naive ends at 0.56 and Threshold at 0.54.}
\end{figure}
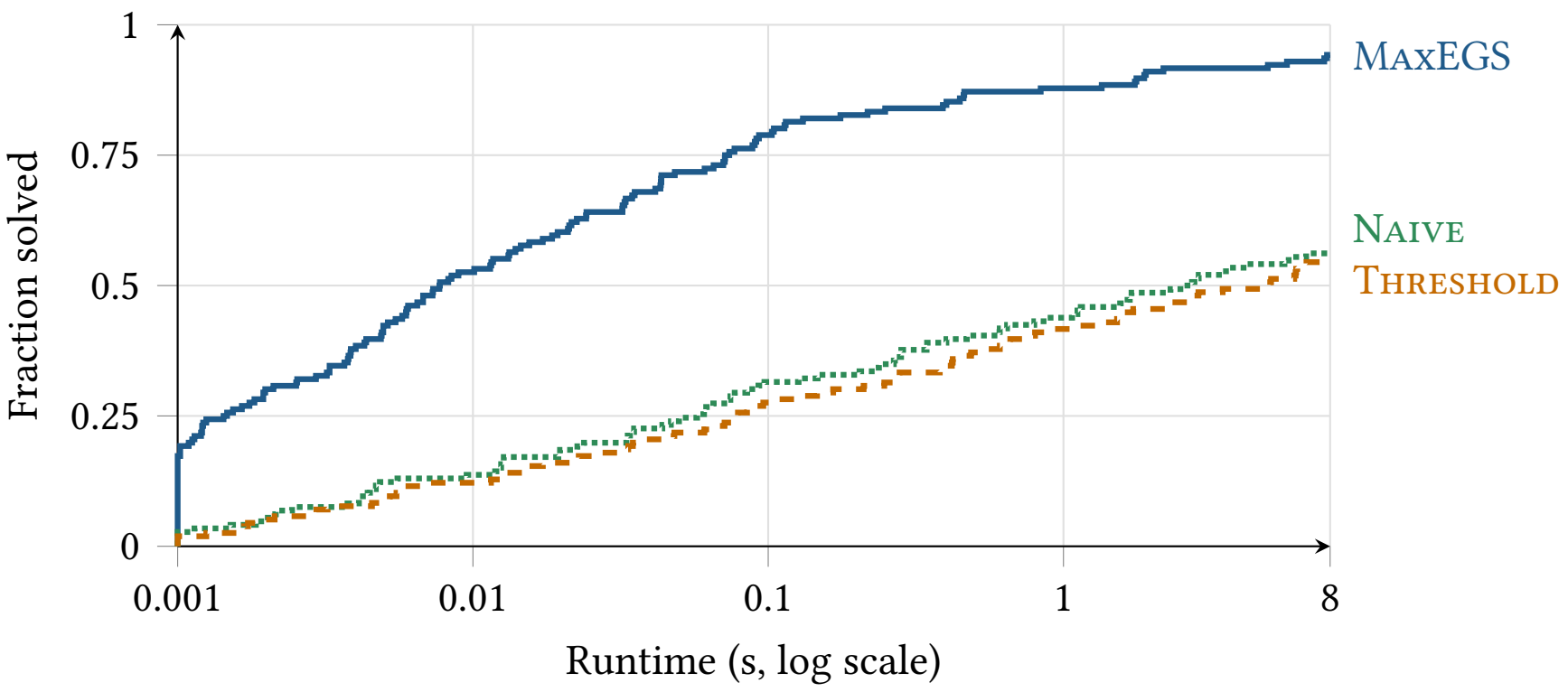

Table~\ref{tab:main} and Figure~\ref{fig:cdf} give the results. \MaxEGS\ solves 147 of 156 instances, against
85 for \Threshold\ and 82 of the 146 that \Naive\ attempts. Whenever more than one method finishes, they report
the same optimum. \Threshold\ and \Naive\ behave alike because most of their timeouts come from a
single expensive call to the shared enumerator. A better inner engine, for example one based on a SAT encoding, could narrow
their gap to \MaxEGS.

On \textsc{Perturbed}, \MaxEGS\ certifies the optimum $n-1$ on the 72 instances it solves. An exact synthesizer
that must cover all of $E^+$ with a single CQ has no solution on any of the 75.

\subsection{Comparison with EGS on clean labels}

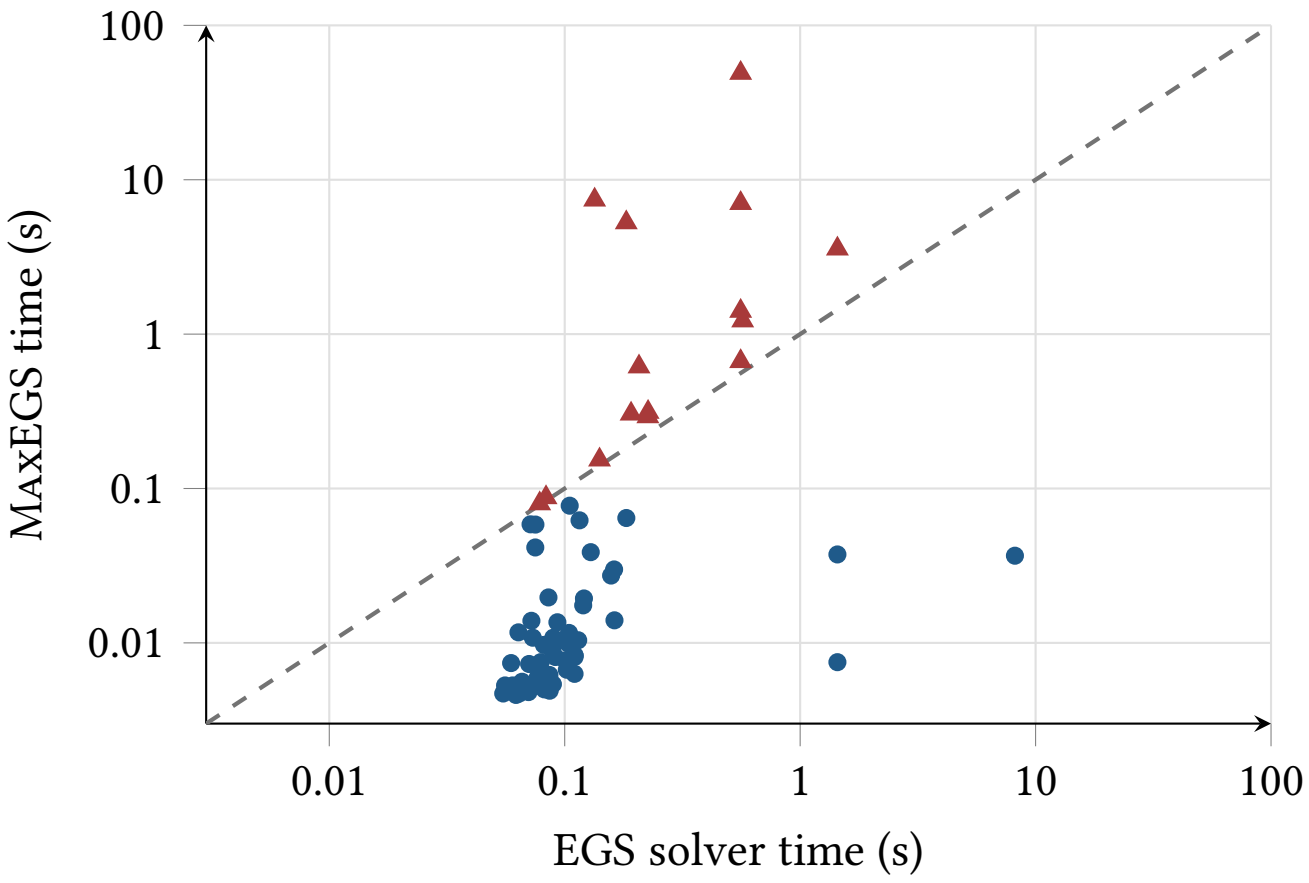
\begin{figure}[t]
\begin{tikzpicture}
\begin{axis}[width=0.62\linewidth,height=6.2cm,xmode=log,ymode=log,xmin=0.003,xmax=100,ymin=0.003,ymax=100,
 xtick={0.01,0.1,1,10,100},xticklabels={0.01,0.1,1,10,100},ytick={0.01,0.1,1,10,100},yticklabels={0.01,0.1,1,10,100},
 xlabel={EGS solver time (s)},ylabel={\MaxEGS\ time (s)},grid=major,grid style={black!12},axis lines=left,
 tick align=outside,minor tick style={draw=none},label style={font=\small},ticklabel style={font=\small}]
\addplot[black!55,dashed,thick,domain=0.003:100,samples=2] {x};
\addplot[only marks,mark=*,mark size=1.5pt,cMaxEGS] table[x=egs,y=maxegs] {scatter-faster.dat};
\addplot[only marks,mark=triangle*,mark size=2.1pt,cSlow] table[x=egs,y=maxegs] {scatter-slower.dat};
\end{axis}
\end{tikzpicture}
\caption{Time per \textsc{Clean} target. Below the diagonal (circles, 60 targets) \MaxEGS\ is faster; above it
(triangles, 15 targets) EGS is faster.}\label{fig:egs}
\Description{Log-log scatter plot of 75 targets. Most points lie below the diagonal, near 0.01 seconds for MaxEGS and 0.1 seconds for EGS.}
\end{figure}

The price of robustness can be measured on tasks where it is not needed. On the 75 \textsc{Clean} targets EGS
solves the exact task and \MaxEGS\ solves the soft one on the same examples (Figure~\ref{fig:egs}). All 75 targets
are plotted, including the three that stop at the search cap in Table~\ref{tab:main}. Counting
solver time only, \MaxEGS\ is a median $10.3\times$ faster and is at least as fast on 60 of 75 targets. On the
other 15 the median slowdown is $2.1\times$, and four are slower by $3\times$ or more. The worst case is
$88\times$: 49\,s against 0.56\,s, well past the 8\,s budget of Table~\ref{tab:main}. The median does not
hinge on the three unsolved targets: leaving out any three of the 75 keeps it between $9.7\times$ and $10.5\times$. Counting end-to-end
time, the median speedup is $49.9\times$ and \MaxEGS\ is at least as fast on 68 of 75 targets. End-to-end time
includes process start-up, which is costly for EGS because it runs on the Java virtual machine.

These figures compare two implementations as well as two algorithms. EGS also solves a more general problem. It returns
unions of CQs and places no bound on the size of a rule.

\subsection{Sensitivity to the time budget}

\begin{table}[t]
\caption{\textsc{Perturbed} instances solved (of 75) and median time in seconds under three budgets. These are separate
runs from Table~\ref{tab:main}, so the medians at 8\,s differ.}\label{tab:budget}
\begin{tabular}{lrrrrrr}
\toprule
& \multicolumn{2}{c}{\Naive} & \multicolumn{2}{c}{\Threshold} & \multicolumn{2}{c}{\MaxEGS}\\
\cmidrule(lr){2-3}\cmidrule(lr){4-5}\cmidrule(lr){6-7}
Budget & solved & median & solved & median & solved & median\\
\midrule
4\,s & 36 & 0.117 & 35 & 0.119 & 70 & 0.016\\
8\,s & 38 & 0.144 & 39 & 0.216 & 72 & 0.014\\
16\,s & 36 & 0.192 & 37 & 0.284 & 72 & 0.045\\
\bottomrule
\end{tabular}
\end{table}

Table~\ref{tab:budget} repeats the \textsc{Perturbed} runs with budgets of 4, 8 and 16\,s. The gap between
\MaxEGS\ and the baselines is stable. \MaxEGS\ gains two instances from 4 to 8\,s and none from 8 to 16\,s. The three
it never solves stop at the search cap at every budget. Both baselines solve two fewer instances at 16\,s than at 8\,s. A
larger budget should not cost solves, so we attribute differences of this size to variation between runs. The medians vary as well.
For \MaxEGS\ on the 72 instances it solves, the median is 0.007\,s in Table~\ref{tab:main}, and 0.014\,s and 0.045\,s here.
Medians of a few milliseconds should be read as orders of magnitude.

\subsection{Quality of the returned queries}

An optimum on the given examples need not be the intended query. On all 75 \textsc{Clean} targets,
including the three without a certified optimum, the CQ returned
by \MaxEGS\ has at most as many atoms as the rule found by EGS: the same number on 72 and fewer on three. On the
\textsc{Perturbed} instances it solves, \MaxEGS\ returns a rule with the atom count and body of the original target.

We also tested generalization. For the 52 \textsc{Clean} targets with at least two positives, we split the
positives 80/20 with a fixed seed, ran \MaxEGS\ on the larger part with all hard negatives, and evaluated the
result on the held-out positives. \MaxEGS\ finished on 49 of the 52, and each returned CQ derives every
held-out positive. The returned CQs also exclude every hard negative, but this is guaranteed because all of them were
given as hard constraints.

\subsection{Limitations}

\paragraph{The perturbation is mild.} In \textsc{Perturbed}, the injected tuple is also listed as a hard
negative. An intersection of the two label sets would find it without any synthesis. The set therefore tests
whether each method returns the right optimum when the exact task is infeasible. It does not test recovery
from realistic label noise, where a wrong positive does not appear among the negatives. That experiment is future
work.

\paragraph{Scope.} \MaxEGS\ returns one CQ and takes the negatives as hard. Its result is optimal among CQs of bounded
size, not among all CQs. Unions of CQs, recursion, negation and soft negatives are not covered.
We also do not compare with noise-tolerant learners such as those in Section~\ref{sec:related}.

\section{Related Work}\label{sec:related}

\paragraph{Noise in example-guided synthesis.} The closest work is an adaptation of EGS to noisy
examples~\cite[Chapter~6]{thakkarthesis}. Given a threshold $\epsilon$, the procedure
EGS-R looks for a union of CQs that derives at least a $1-\epsilon$ fraction of the positives and at most an
$\epsilon$ fraction of the negatives. The user has to supply the threshold. \MaxEGS\ needs no threshold and
returns a query of maximum score. In exchange it is limited to one CQ and to hard negatives, where EGS-R allows
errors in both kinds of label.

\paragraph{Inductive logic programming.} Hocquette et al.~\cite{maxsynth} learn logic programs of minimal
description length from noisy data. Their system learns small programs independently and uses a MaxSAT solver to
choose a combination. It is called MaxSynth and should not be confused with our algorithm. Their programs may be recursive, and their objective trades errors against program size, whereas ours counts
satisfied soft examples. The system builds on learning from failures~\cite{popper}. ILASP~\cite{ilasp} learns
answer set programs and lets each example carry a penalty. Examples with an infinite penalty must be covered, and the system
minimizes the length of the program plus the penalties of the examples it does not cover. This split into mandatory and
optional examples is close to ours. The difference is in the hypothesis language, the size term in the objective, and
the algorithm. Progol~\cite{progol} constructs the most specific clause that entails an example and then runs an admissible
A*-like search from general to specific, guided by a compression measure. \MaxEGS\ searches in the same direction. It
maximizes the number of soft examples derived, not compression, and it does not start from a chosen example.

\paragraph{Synthesis from incorrect examples.} Handa and Rinard~\cite{handa} synthesize programs that minimize
a combination of loss on noisy data and program complexity, using weighted tree automata. Peleg and
Polikarpova~\cite{bester} return a ranked list of programs that satisfy part of the specification. Both target
programs that compute functions. We target queries, where outputs are sets and specialization shrinks them.

\paragraph{Query synthesis.} Several systems synthesize SQL queries~\cite{scythe} or Datalog
programs~\cite{alps,difflog,prosynth} from input-output examples. In database theory, ten Cate et
al.~\cite{tencate} study the CQs that fit a set of labeled examples, and Barcel\'o et al.~\cite{barcelo} study
classification with CQ features and also discuss approximate separability.

\paragraph{Maximum satisfiability.} Partial MaxSAT~\cite{fumalik} is the propositional counterpart of
Definition~\ref{def:max}, and our \Threshold\ baseline follows a standard way to solve it.

\section{Conclusion}

EGS shows that the examples themselves can guide the search for a relational query, provided that every label
is right. \MaxEGS\ relaxes that condition for single conjunctive queries: positive labels that are marked as soft may be
wrong. It uses the fact that specializing a query only loses tuples, turns the number of soft examples still derived into a
bound, and returns a query of maximum score. The examples that the query does not derive are the ones to re-examine. The next steps are realistic label noise, soft negatives, and a comparison
with noise-tolerant learners.

\begin{acks}
This work was supported by the Anusandhan National Research Foundation (ANRF), Government of India, under the
Prime Minister Early Career Research Grant ANRF/ECRG/2025/001136/ENS. The formulation of the maximum synthesis
problem (Definition~\ref{def:max}) was given by Aalok Thakkar. AI tools were used for research and writing.
\end{acks}

\bibliographystyle{ACM-Reference-Format}
\bibliography{refs}

\end{document}